\documentclass{article}

\PassOptionsToPackage{numbers,sort&compress}{natbib}
\usepackage[preprint]{neurips_2026}

\usepackage[utf8]{inputenc}
\usepackage[T1]{fontenc}
\usepackage{hyperref}
\usepackage{url}
\usepackage{booktabs}
\usepackage{multirow}
\usepackage{amsfonts}
\usepackage{amsmath}
\usepackage{microtype}
\usepackage{xcolor}
\usepackage{graphicx}
\usepackage{textcomp}

\hypersetup{colorlinks=true,linkcolor=blue!50!black,citecolor=blue!50!black,urlcolor=blue!50!black}

\makeatletter
\newcommand{\flushfloats}{\par\begingroup\let\@elt\relax
  \edef\@tempa{\@botlist\@deferlist\@dbldeferlist}%
  \ifx\@tempa\@empty\else\clearpage\fi\endgroup}
\makeatother

\newcommand{\ipa}[1]{[#1]}

\title{VoXtream3: Efficient Streaming Multilingual TTS}

\author{%
  Nikita Torgashov \quad Gustav Eje Henter \quad Gabriel Skantze \\
  Department of Speech, Music and Hearing \\
  KTH Royal Institute of Technology, Stockholm, Sweden \\
  \texttt{\{nikitat,ghe,skantze\}@kth.se}
}

\begin{document}

\maketitle

\begin{abstract}
We present VoXtream3, a zero-shot text-to-speech (TTS) model that speaks 80 languages
and streams both its text input and its audio output. It extends
the full-stream VoXtream models in two ways. First, a hybrid head generates the 32
codebooks of the Mimi codec in four steps per frame, three autoregressive steps and one
mixture-of-Gaussians step that predicts the continuous latent of the remaining 28
codebooks, instead of one autoregressive step per codebook. Second, text is represented
by phonemes of the International Phonetic Alphabet rather than by subwords: every
phoneme is decomposed into a root and its stress, length, tone and articulation
attributes, so that 157 root phonemes are shared by all languages, and a language
embedding is added to every phoneme. Trained on 103.3k hours of speech, against 0.6M to
more than 10M hours for comparable systems, VoXtream3 is competitive with much larger
models on English, Chinese, multilingual and cross-lingual zero-shot benchmarks, and
its character error rate is below 10\% in 71 of the 72 FLEURS languages it was evaluated
on. It generates speech 11 times faster than real time with a first-packet latency of
20\,ms on a consumer GPU, runs in real time on a single CPU core, and keeps both
intelligibility and the voice of the prompt over several minutes of speech. The code
\mbox{\url{https://github.com/herimor/voxtream}} and the model
\mbox{\url{https://huggingface.co/herimor/voxtream3}} are available.
\end{abstract}

\section{Introduction}

Zero-shot text-to-speech (TTS) models now clone a voice from a few seconds of audio with
near-human intelligibility
\citep{wang2023valle,le2023voicebox,anastassiou2024seedtts,chen2025f5tts,wang2025maskgct}.
Recent work has pushed language coverage from one or two languages to dozens and even
hundreds \citep{casanova2024xtts,pratap2024mms,lux2024toucan,du2025cosyvoice3,zhu2026omnivoice,fishaudios2},
mostly by scaling the same recipe: a language-model backbone of one to several billion
parameters, subword text tokens, and between half a million and more than ten million
hours of training speech (Table~\ref{tab:models}).

Interactive applications ask for something else. A conversational agent driven by a
large language model receives its text token by token and has to start speaking before
the sentence is complete \citep{schlangen2009incremental,skantze2013incremental}. That
calls for a \emph{full-stream} model, one that consumes text incrementally and emits
audio with a latency of a few tens of milliseconds, small enough to run next to the
language model or on a user's device. The multilingual systems closest to this setting
each cover only a part of it. CosyVoice3 \citep{du2025cosyvoice3} streams, but supports
nine languages. Audio8-TTS \citep{audio8tts} is small and fast, but is not full-stream
and supports 23 languages. OmniVoice \citep{zhu2026omnivoice} covers more than 600
languages, but is a non-autoregressive model that needs the whole text before it
generates.

VoXtream \citep{torgashov2026voxtream} and VoXtream2 \citep{torgashov2026voxtream2} are
full-stream models built on a monotonic alignment between phonemes and audio frames:
they start speaking after the first word and run several times faster than real time on
a consumer GPU. Both speak English only, and both spend most of their time in a depth
transformer that predicts the codebooks of each audio frame one after another.

This report describes VoXtream3, which keeps the full-stream design and the dynamic
speaking-rate control of VoXtream2 and changes two things:
\begin{enumerate}
\item \textbf{A hybrid autoregressive and mixture-of-Gaussians head.} The depth
transformer predicts only the first three acoustic codebooks of a frame. A
mixture-of-Gaussians (MoG) head then predicts, in a single step, the continuous latent
of the remaining 28 codebooks, which is passed to the codec decoder and to the next step
of the model as it is. All 32 codebooks of the Mimi codec \citep{defossez2024moshi} are
covered in four steps instead of 31, and the embedding tables of the 28 codebooks are no
longer needed (Section~\ref{sec:head}).
\item \textbf{A decomposed phoneme vocabulary shared by all languages.} Text is
converted to phonemes of the International Phonetic Alphabet (IPA), and every phoneme
is split into a root and a handful of attributes. A vocabulary of 157 roots, 17 tones
and 16 articulation marks covers 80 languages; a language embedding added to every
phoneme tells the model which language it is speaking (Section~\ref{sec:text}).
\end{enumerate}

A small, shared text vocabulary is what lets the model learn 80 languages from little
data. VoXtream3 is trained on 103.3k hours, of which only 26k hours are neither English
nor Mandarin, and 30 languages have less than 100 hours. With 0.47B parameters it is
the smallest model in Table~\ref{tab:models}, and it uses less than a fifth of the
training data of any system there that reports it.

Despite this, VoXtream3 is competitive with much larger systems. In English it has the
lowest WER on Seed-TTS \textit{test-en} among the systems compared. On the 24 languages
of the MiniMax test set its average error rate is one of the lowest,
and on CV3-Eval it shares the lowest average error rate on the multilingual subset
and has less than half the cross-lingual error rate of CosyVoice3. On the 72 FLEURS languages it supports, its
character error rate (CER) is at most 5\% in 66 languages and below 10\% in 71. On an RTX
3090 it generates 11 times faster than real time with a first-packet latency of 20\,ms
in full-stream mode, and its 8-bit version runs four times faster than real time on one
core of an Apple M4. It also generates long-form speech: on LibriSpeech-Long its WER is
1.63\% and its speaker similarity stays almost constant over three and a half minutes.

\begin{table}[t]
\caption{Open-weight multilingual zero-shot TTS systems that support at least five
languages, sorted by size. Params: the generative model without audio codec (speech
tokenizer and vocoder) and speaker encoder; Data and Lang.: training hours and supported languages as reported by
the developers (--: not reported).}
\label{tab:models}
\centering
\small
\begin{tabular}{lrrr}
\toprule
Model & Params & Data (h) & Lang. \\
\midrule
Fish Audio S2 \citep{fishaudios2} & 4.6B & 10M+ & 80+ \\
VoxCPM2 \citep{voxcpm2} & 2.3B & 2M+ & 30 \\
Qwen3-TTS-1.7B \citep{qwen3tts} & 1.7B & 5M+ & 10 \\
FireRedTTS3 \citep{fireredtts3} & 1.7B & 2.6M+ & 24 \\
CosyVoice3-0.5B \citep{du2025cosyvoice3} & 0.8B & 1M & 9 \\
OmniVoice \citep{zhu2026omnivoice} & 0.6B & 581k & 646 \\
Audio8-TTS \citep{audio8tts} & 0.6B & -- & 23 \\
\midrule
VoXtream3 (ours) & \textbf{0.47B} & \textbf{103.3k} & 80 \\
\bottomrule
\end{tabular}
\end{table}

\section{Method}

\subsection{Overview}
\label{sec:overview}

\begin{figure}[t]
\centering
\includegraphics[width=\linewidth]{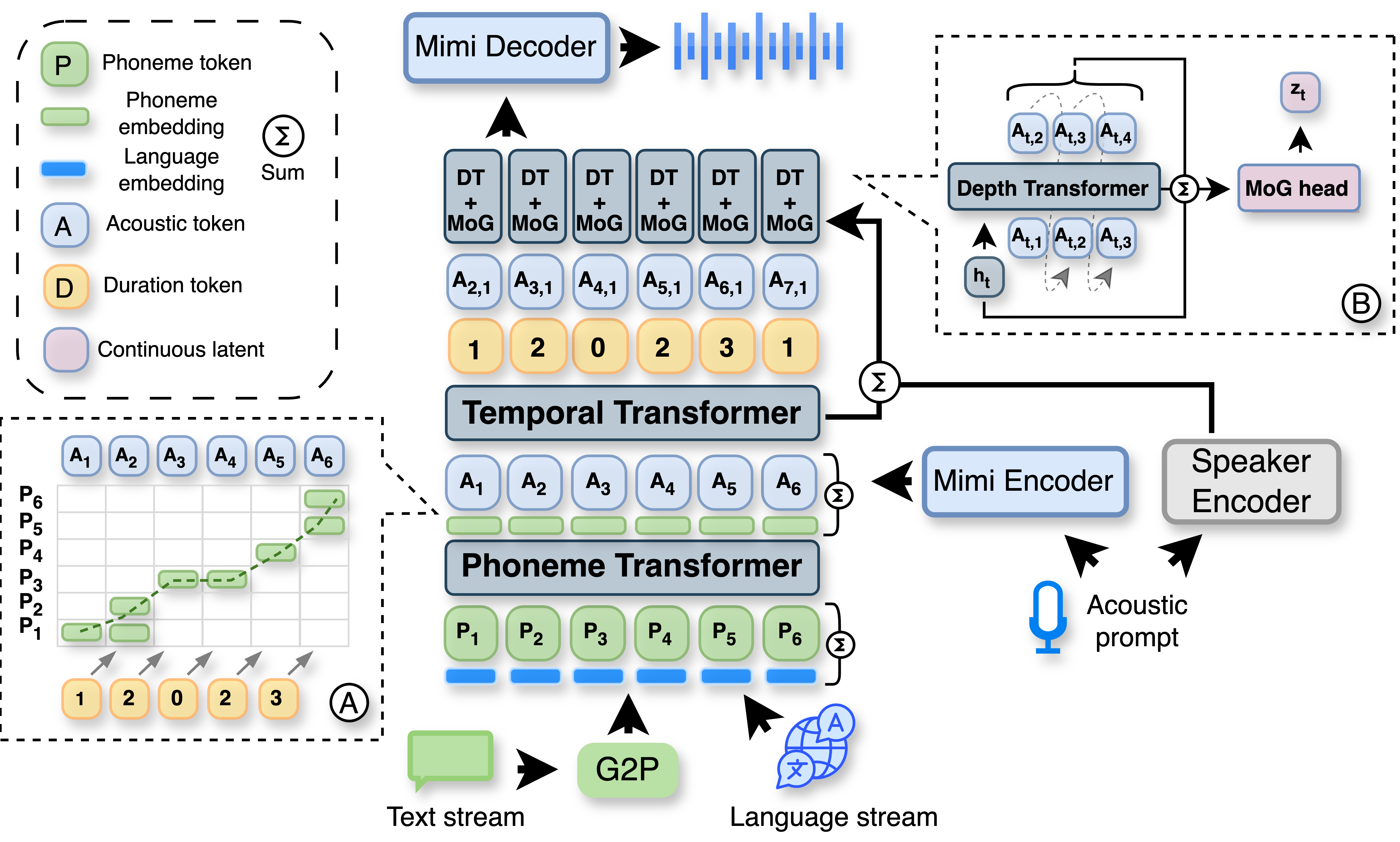}
\caption{Architecture of VoXtream3. The Phoneme Transformer encodes the phoneme stream;
the Temporal Transformer predicts the semantic and the duration token of every frame
(inset A: the monotonic alignment the duration tokens describe). Inset B: the hybrid
head. The Depth Transformer predicts the first three acoustic codebooks one by one, and
the MoG head predicts the latent $z_t$ of the remaining 28 codebooks in one step.}
\label{fig:architecture}
\end{figure}

VoXtream3 follows the architecture of VoXtream2 \citep{torgashov2026voxtream2}, shown in
Figure~\ref{fig:architecture}. Speech is represented by the tokens of the Mimi codec
\citep{defossez2024moshi}: at 12.5 frames per second, every 80\,ms frame $t$ has one
semantic token $A_{t,1}$ and 31 acoustic tokens $A_{t,2},\dots,A_{t,32}$ of a residual
vector quantizer (RVQ), each from a codebook of 2{,}048 entries.

A grapheme-to-phoneme (G2P) front end turns the incoming text into phonemes. The
\emph{Phoneme Transformer} (PT) encodes them incrementally, with a look-ahead of a few
phonemes, so that it can run on a text stream. The autoregressive \emph{Temporal
Transformer} (TT) runs over audio frames. At each frame it reads the audio of the
previous frame and the embedding of the phoneme the frame is aligned to, and predicts
the semantic token jointly with a \emph{duration token}. The duration token says by how
many phonemes the alignment advances (0, 1 or 2) and how many phonemes the frame holds
(1 or 2), which makes the alignment between phonemes and frames monotonic and lets the
model start speaking as soon as the first phonemes arrive. A head then generates the
acoustic tokens of the frame from the TT output $h_t$, which also carries the embedding
of the target speaker, and the Mimi decoder turns the frame into audio. In VoXtream2
this head is a \emph{Depth Transformer} (DT) that predicts 15 acoustic codebooks one by
one.

The voice is given by an acoustic prompt of a few seconds. Its Mimi tokens open the
audio stream, and a speaker encoder (ReDimNet2, \citealp{redimnet2}) gives the speaker
embedding. As in VoXtream2, the text of the prompt is masked, so no transcript of the
prompt is needed and the prompt may be in another language than the text.

\subsection{Hybrid AR + MoG head}
\label{sec:head}

In VoXtream2 the Depth Transformer takes 62\% of the time of a frame
\citep{torgashov2026voxtream25}. Its cost grows with the number of codebooks, yet the
codebooks are not equally important: in Mimi, the first four acoustic codebooks hold
89\% of the energy of all 31. We therefore keep the autoregressive steps for the first
codebooks, where a discrete distribution and sampling matter most, and predict all the
others at once in the continuous latent space of the codec. We call this the hybrid
head. Its MoG step follows the MoG heads of ResGen \citep{kim2024resgen} and
VoiceChat-TTS \citep{casanova2026voicechattts}. GIVT \citep{tschannen2024givt} also
predicts real-valued latents with a Gaussian mixture. The VoXtream2.5 report
\citep{torgashov2026voxtream25} gives more details and figures on the head.

\paragraph{Autoregressive steps.} Let $e_k(\cdot)\in\mathbb{R}^{256}$ be the codebook
vector of acoustic level $k$ in the latent space of the Mimi quantizer, scaled to unit
variance per dimension. A two-layer Depth Transformer, started from $h_t$ and the
embedding of the semantic token, predicts $A_{t,2}$, $A_{t,3}$ and $A_{t,4}$ one after
another with a cross-entropy loss, each token being the input of the next step.

\paragraph{MoG step.} The remaining 28 codebooks are represented by the sum of their
codebook vectors,
\begin{equation}
z_t = \sum_{k=5}^{32} e_k(A_{t,k}) \in \mathbb{R}^{256},
\end{equation}
which is the part of the quantized codec latent that the first three acoustic codebooks
leave. The MoG head models $z_t$ with a mixture of $K = 1024$ Gaussians,
\begin{equation}
p(z_t \mid x_t) = \sum_{k=1}^{K} \pi_k \, \mathcal{N}\!\left(z_t;\; \sigma\, U_k m_k + \mu,\; \sigma^2 I\right).
\end{equation}
Its input $x_t$ is the sum of the last output of the Depth Transformer, a learned step
embedding, a projection of $h_t$ and a projection of the latent of the three predicted
codebooks, $\sum_{k=2}^{4} e_k(A_{t,k})$. A three-layer residual MLP maps $x_t$ to
features from which linear layers predict the mixture weights $\pi$, a shared offset
$\mu$, a shared scale $\sigma$ and, for every component, coordinates
$m_k\in\mathbb{R}^{64}$ in a learned basis $U_k\in\mathbb{R}^{256\times 64}$. The head is
trained as in VoiceChat-TTS: with the responsibilities $q_k \propto
\mathcal{N}(z_t; \sigma U_k m_k + \mu, \sigma^2 I)$ held fixed, the loss is the
component negative log-likelihood weighted by $q$ plus the divergence
$\mathrm{KL}(q \,\|\, \pi)$. At inference the head returns the mean of the most likely
component, so the step is deterministic and costs one pass of an MLP.

\paragraph{Using the latent directly.} ResGen and VoiceChat-TTS refine the predicted
latent over several iterations and quantize it with the RVQ of the codec into discrete
tokens. These tokens are the input of the next step and of the codec decoder. VoXtream3
predicts the latent in one step and does not quantize it. The predicted latent
is added to the codebook vectors of the semantic token and of the three autoregressive
codebooks and decoded by Mimi, and the input of the TT for the next frame is
\begin{equation}
a_t = \sum_{k=1}^{4} E_k(A_{t,k}) + W z_t,
\end{equation}
where $E_k$ are the token embeddings of the first four codebooks and $W$ is a linear
projection of the latent. The frames of the acoustic prompt enter in the same way, with
$z_t$ computed from their tokens. Since only four codebooks are embedded, the embedding
tables of the other 28 are not needed. This removes 59M parameters (28 codebooks of
2{,}050 tokens in 1{,}024 dimensions) and takes the model from 514M trainable
parameters in VoXtream2.5 to 456M. We observed no loss of quality from it.

\subsection{Multilingual text representation}
\label{sec:text}

Most recent multilingual TTS models read text as subword tokens of a pre-trained
language model \citep{du2025cosyvoice3,zhu2026omnivoice,qwen3tts}. This avoids a
front end, but the model must then learn the pronunciation of every language from
audio, and the token inventory is specific to each script. We take the opposite route
and give the model phonemes, as VoXtream2 does for English. Phonemes are a small
inventory that languages share to a large extent, so a sound learned in one language is
available to the others. Earlier multilingual systems have used IPA symbols or
articulatory features for the same reason \citep{lux2022articulatory,lux2024toucan}.

\paragraph{Decomposed IPA vocabulary.} A phonemizer writes a phoneme as a base letter
with marks on it. Treating every such combination as a token of its own does not scale:
the front ends we use produce about 1{,}400 distinct symbols over our training data,
most of them rare. We therefore decompose every phoneme into parallel streams, as
listed in Table~\ref{tab:streams}. The \emph{root} is what is left when the stress
mark, a trailing length mark, the tone letters and the diacritics of secondary
articulation are taken off the phoneme. For example, \ipa{t\textsuperscript{h}} and
\ipa{t\textsuperscript{j}} are the root \ipa{t} with the marks \emph{aspirated} and
\emph{palatalized}; a stressed long vowel \ipa{\textquotesingle a:} is the root \ipa{a}
with primary stress and length; and a Mandarin vowel in the falling tone,
\ipa{a\textsuperscript{51}}, is the same root with a tone. Affricates and diphthongs
stay roots of their own. The roots are taken from the pooled phoneme counts of the
training data, and a phoneme whose root is not among them is mapped to an unknown
token.

\begin{table}[t]
\caption{Streams of the phoneme representation. Every stream has a token for ``none''
in addition to the values listed; the embedding of a phoneme is the sum of the
embeddings of its tokens.}
\label{tab:streams}
\centering
\small
\begin{tabular}{llr}
\toprule
Stream & Values & Tokens \\
\midrule
Root & 157 root phonemes and 5 special tokens & 162 \\
Stress & primary, secondary, Russian word stress & 4 \\
Length & long & 2 \\
Tone & 17 tone contours & 18 \\
Mark & 16 secondary articulations (aspirated, palatalized, nasalized, \dots) & 17 \\
Punctuation & . , ? ! after the word the phoneme ends & 5 \\
End of word & set on the last phoneme of a word & 2 \\
\bottomrule
\end{tabular}
\end{table}

The resulting vocabulary has 157 roots, three stress marks, one length mark, 17 tones
and 16 marks, 210 embedding vectors in all with the special tokens, and it covers more
than 99.9\% of the phoneme tokens of the training data in 80 languages. The embedding of
a phoneme is the sum of the embeddings of its tokens, so a rare combination such as an
aspirated consonant of a low-resource language is composed of parts that are trained by
every language that has them.

Two more streams replace extra tokens of VoXtream2: punctuation is attached to the
last phoneme of the word it follows instead of being inserted into the sequence, and an
end-of-word flag marks word boundaries, so the phoneme sequence stays one-to-one with
the phonemes of the alignment.

\paragraph{Language embedding.} The same phoneme string is not pronounced in the same
way in two languages. We therefore learn one embedding per language, plus one for an
unknown language, and add it to every phoneme embedding at the input of the PT. Because
the label is given per phoneme, the language can change from one word to the next
within a stream.

\paragraph{Text front ends.} For 72 of the 80 languages, text is normalized and
converted to IPA by eSpeak~NG \citep{espeakng}. Eight languages whose script eSpeak~NG
cannot read reliably have front ends of their own that write the same phoneme alphabet:
Mandarin (pypinyin with jieba word segmentation and tone sandhi;
\citealp{pypinyin,jieba}), Cantonese (ToJyutping and the word list of PyCantonese;
\citealp{tojyutping,lee2022pycantonese}), Japanese (Open JTalk; \citealp{openjtalk}),
Thai (PyThaiNLP with the thaig2p model; \citealp{pythainlp}), Hebrew (renikud;
\citealp{renikud}), Arabic (diacritization with CATT, then eSpeak~NG;
\citealp{alasmary2024catt}), and Maltese and Mongolian (Epitran;
\citealp{mortensen2018epitran}). Russian word stress, which the spelling does not
show, is placed by RUAccent \citep{ruaccent} and has a stress token of its own, and
Russian numbers are written out in the grammatical form their context asks for before
phonemization.

OmniVoice \citep{zhu2026omnivoice} reads subword tokens and, to handle corner cases
such as Chinese polyphonic characters, replaces a share of the words by Pinyin or CMU
phonemes during training, so that a user can override a pronunciation. In VoXtream3
the phonemes are the only text input, so the pronunciation of every word in every
language is explicit and can be corrected at the input: by a stress mark written into
a Russian word, or by replacing the output of the front end.

\subsection{Long-form generation}
\label{sec:longform}

A streaming model has to keep speaking for as long as text arrives, well beyond the
length of its training samples. VoXtream3 bounds the context of the TT with an
attention sink \citep{xiao2024streamingllm}: the TT attends to the acoustic prompt,
which is always kept, and to the most recent frames within a window of 625 frames
(50\,s). When the window is full, the cache is rebuilt from the prompt and a short tail
of recent frames. The same mask is used in training, so the model learns to rely on a
prompt that may lie far behind the current frame.

\citet{lim2026attentionbias} show for VoXtream2 that this alone does not prevent the
voice from drifting, and that adding a constant bias to the attention logits of the
prompt keys does, without retraining. We adopt this attention bias in all layers and
heads of the TT, with a value of 1, after 50\,s of generated audio.

\subsection{Classifier-free guidance and speaking-rate control}
\label{sec:cfg}

VoXtream2 applies classifier-free guidance (CFG) to every conditioning signal, following
Koel-TTS \citep{ho2021cfg,hussain2025koeltts}, with a scale of 1.5 in the TT and 3.0 in
the DT. In VoXtream3 the language label is one more signal that is dropped in training
and in the unconditional branch, and a single scale $\gamma = 2$ is used everywhere: for
the logits of the TT and of the autoregressive steps of the head, and for the features
of the MoG head before the mixture parameters are computed.

The dynamic speaking-rate control of VoXtream2 is inherited without change. It matches
the distribution of the duration tokens to that of a target rate while the model
generates, and since the duration tokens are the same in every language, it now applies
to all 80 languages.

\section{Experimental setup}

\subsection{Training data}
\label{sec:data}

The training set has 103.3k hours of speech in 80 languages, from 25 public corpora
(Appendix~\ref{app:data}). English accounts for 53.8k hours, taken from the English part
of Emilia \citep{ds_emilia} and from HiFiTTS-2 \citep{ds_hifitts2}, and Mandarin for
23.5k hours. The other 78 languages share 26.0k hours: 68 languages have less than 500
hours, 30 less than 100 hours and four less than 20 hours
(Table~\ref{tab:languages}). Disk space and compute were limited, so we used only a
part of the largest corpora and selected a subset of some others by automatic quality
scores (MOS predictions and ASR error rates); Table~\ref{tab:sources} lists what was
taken from each corpus.

Every utterance goes through the same pipeline:
\begin{enumerate}
\item \textbf{Audio.} The audio is converted to mono at 24\,kHz. Corpora that exist
only at 16\,kHz are first restored to full band with Sidon \citep{nakata2026sidon}.
Long silences are cut with Silero VAD \citep{silerovad}, and the loudness is
normalized to $-23$\,LUFS \citep{itu2015bs1770}.
\item \textbf{Text.} The transcript is normalized and phonemized by the front end of
its language (Section~\ref{sec:text}).
\item \textbf{Alignment.} Phonemes are aligned to the audio in two stages. Words are
aligned first, with the UnitY2 aligner of Seamless \citep{seamless2023} for the 37
languages it supports and with the MMS forced aligner \citep{pratap2024mms} for the
other 43. Clap-IPA \citep{zhu2024clapipa} then aligns the phonemes inside each word
span. Clap-IPA alone, which VoXtream2 used, drifts on long utterances; restricted to
the span of a word it does not.
\item \textbf{Speaker and codec.} A speaker embedding is extracted from the first three
seconds of the utterance with ReDimNet2 \citep{redimnet2}, and the audio is encoded
with Mimi.
\end{enumerate}

Two filters remove utterances whose transcript cannot be what the audio says: a
transcript filter (speech rate, repeated words, word length and foreign script, with
per-language thresholds set at the tails of their distributions) and an alignment
filter, which fits a duration model per language and phoneme and drops failed
alignments and the 2\% of each language with the least plausible durations. A language
is kept if at least ten hours remain. The recordings, speakers and sentences of the test
sets were removed from FLEURS-R and Common Voice, the two corpora the multilingual test
sets are drawn from (Appendix~\ref{app:overlap}).

A training sample is about 80\,s of one voice. Where a corpus labels its speakers, the
utterances of a speaker are grouped; where it does not, utterances are clustered by
their speaker embeddings and each cluster is cut into samples. Training crops 60\,s
from a sample.

\subsection{Model details}

The transformers follow the Llama~3 architecture \citep{dubey2024llama3} with an
embedding size of 1{,}024: 6 layers in the PT, 12 in the TT and 2 in the DT. The MoG
head has three residual MLP layers with a hidden size of 4{,}096. The model has 0.47B
parameters: 456M trainable ones, of which the PT has 91M, the TT 182M, the DT 30M and
the MoG head 123M, and 16M for the frozen codebook vectors of the codec that the head
works with.

\subsection{Training}

VoXtream3 is trained in two stages. The first is English: we start from VoXtream2.5
\citep{torgashov2026voxtream25}, a model with the hybrid head trained on the 53.8k
English hours. Its phoneme embeddings are laid out for the multilingual vocabulary, so
that every English phoneme keeps its embedding: a root the model has not seen is drawn
from the distribution of the roots it knows, and the tone, mark and language embeddings
start at zero.

In the second stage the model is trained on all 80 languages for ten epochs. The
acoustic side, that is the audio embeddings, the DT and the MoG head, is frozen, and
the PT, the TT and the text and language embeddings are updated. We use AdamW
\citep{loshchilov2019adamw} with a learning rate warmed up from $10^{-5}$ to $10^{-4}$
during the first epoch, a batch size of 64 per GPU on four H200 GPUs and mixed
precision. The
first 3 to 10 seconds of a crop serve as the acoustic prompt, whose text is masked, and
each conditioning signal is dropped with a probability of 0.1 for classifier-free
guidance. One epoch takes about three and a half hours.
Appendix~\ref{app:scratch} compares this with training all parameters from scratch.

\subsection{Inference}

All results are obtained with one model and one configuration: $\gamma = 2$ for all
conditions, an attention window of 625 frames and the prompt attention bias of
Section~\ref{sec:longform}. The acoustic prompt is normalized in loudness.
On a GPU the model runs in bfloat16. For CPUs, the transformers are converted
to 8-bit integer weights in the GGUF format and run with llama.cpp \citep{llamacpp}.

\subsection{Evaluation}
\label{sec:evaluation}

\paragraph{Benchmarks.} We evaluate zero-shot voice cloning on:
\begin{itemize}
\item \textbf{English and Chinese}: Seed-TTS-Eval \textit{test-en}, \textit{test-zh}
and \textit{test-hard} \citep{anastassiou2024seedtts}, and LibriSpeech-PC
\textit{test-clean} \citep{meister2023librispeechpc} in the cross-sentence protocol of
F5-TTS \citep{chen2025f5tts};
\item \textbf{Multilingual}: the MiniMax test set of 24 languages
\citep{minimaxspeech}; the multilingual, cross-lingual and hard subsets of CV3-Eval
\citep{du2025cosyvoice3}; and FLEURS-Multilingual-102 \citep{zhu2026omnivoice}, on the
72 of its 102 languages that VoXtream3 supports;
\item \textbf{Long-form}: LibriSpeech-Long \textit{dev-clean}
\citep{park2025librispeechlong} in the protocol of \citet{lim2026attentionbias}, where
the opening sentences of each of 281 recordings are the prompt and the rest of its
transcript, up to four minutes of speech, is the text.
\end{itemize}

\paragraph{Metrics.} Intelligibility is the word or character error rate (WER, CER)
between the input text and the transcript of an ASR model: Whisper-large-v3
\citep{radford2023whisper} for English and the multilingual sets, a HuBERT-based
recognizer \citep{hsu2021hubert} for LibriSpeech-PC, Paraformer
\citep{gao2022paraformer} for Chinese and Omnilingual ASR \citep{omnilingualasr} for
FLEURS, as in the protocols of the benchmarks. Speaker similarity (SIM) is the cosine
similarity between speaker embeddings of the prompt and the generated speech, from a
WavLM-based ECAPA-TDNN \citep{chen2022wavlm,desplanques2020ecapa}. Signal quality is
predicted with UTMOS \citep{saeki2022utmos} or DNSMOS \citep{reddy2022dnsmos}.

\paragraph{Streaming.} We report the first-packet latency (FPL), the time from the
first word of the input to the first audio frame, and the real-time factor (RTF), the
generation time divided by the duration of the generated audio. On the GPU the text is
streamed word by word (full stream); on CPUs the text is given at once and the audio is
streamed. The streaming baselines are CosyVoice3, DSM-TTS \citep{zeghidour2025dsm},
VoXtream and VoXtream2, measured on the same GPU.

\paragraph{Baselines.} We compare with open-weight zero-shot systems and take their
results from the literature, with sources in Appendix~\ref{app:provenance}. We evaluated
VoXtream2 with the same scripts as VoXtream3.

\section{Results}

\subsection{English and Chinese}

\begin{table}[!tbp]
\caption{Zero-shot voice cloning in English: WER (\%), speaker similarity (SIM) and
UTMOS. Results marked $^\dagger$ are those of the evaluation by
\citet{zhu2026omnivoice}; \textbf{Bold}: best, \underline{underline}: second best.}
\label{tab:english}
\centering
\small
\setlength{\tabcolsep}{5pt}
\begin{tabular}{lcccccc}
\toprule
 & \multicolumn{3}{c}{Seed-TTS \textit{test-en}} & \multicolumn{3}{c}{LibriSpeech-PC \textit{test-clean}} \\
\cmidrule(lr){2-4}\cmidrule(lr){5-7}
Model & WER $\downarrow$ & SIM $\uparrow$ & UTMOS $\uparrow$ & WER $\downarrow$ & SIM $\uparrow$ & UTMOS $\uparrow$ \\
\midrule
Ground truth & 2.14 & 0.734 & 3.52 & 1.87 & 0.690 & 4.10 \\
\midrule
MaskGCT$^\dagger$ & 2.88 & 0.713 & 3.55 & 2.26 & 0.691 & 3.91 \\
IndexTTS2$^\dagger$ & 2.33 & 0.706 & 3.65 & 2.35 & 0.700 & 4.06 \\
CosyVoice3$^\dagger$ & 2.17 & 0.696 & \underline{3.96} & \underline{1.59} & 0.694 & 4.28 \\
VoxCPM$^\dagger$ & 1.92 & \underline{0.731} & 3.77 & 1.74 & 0.717 & 4.18 \\
F5-TTS$^\dagger$ & 1.85 & 0.664 & 3.72 & 1.89 & 0.655 & 3.89 \\
ZipVoice$^\dagger$ & 1.70 & 0.697 & 3.82 & 1.64 & 0.668 & 3.98 \\
VoXtream2 & 1.68 & 0.682 & 3.78 & 1.80 & 0.669 & 4.20 \\
OmniVoice & 1.60 & \textbf{0.741} & 3.91 & \textbf{1.30} & \textbf{0.729} & 4.28 \\
Qwen3-TTS$^\dagger$ & \underline{1.54} & 0.708 & \textbf{4.16} & 1.60 & 0.704 & \textbf{4.41} \\
\midrule
VoXtream3 & \textbf{1.52} & 0.718 & \underline{3.96} & 1.61 & \underline{0.722} & \underline{4.31} \\
\bottomrule
\end{tabular}
\end{table}

Table~\ref{tab:english} shows the results in English. VoXtream3 has the lowest WER on
Seed-TTS \textit{test-en} (1.52\%); on LibriSpeech-PC its WER of 1.61\% is level with
CosyVoice3 (1.59\%) and Qwen3-TTS (1.60\%) and behind OmniVoice (1.30\%). Its UTMOS is the second highest on both sets, and its speaker
similarity is second on LibriSpeech-PC and third on \textit{test-en}. Compared with
VoXtream2, which was trained on English alone, every metric improves on both sets, the
similarity most (from 0.682 to 0.718 and from 0.669 to 0.722). Covering 80 languages
has thus not cost the model its quality in English.

\begin{table}[!tbp]
\caption{Zero-shot voice cloning in Chinese on Seed-TTS-Eval: CER (\%), speaker
similarity (SIM) and UTMOS. Baseline results are taken from the reports listed in
Appendix~\ref{app:provenance} (--: not reported). \textbf{Bold}: best,
\underline{underline}: second best.}
\label{tab:chinese}
\centering
\small
\setlength{\tabcolsep}{5pt}
\begin{tabular}{lccccc}
\toprule
 & \multicolumn{3}{c}{\textit{test-zh}} & \multicolumn{2}{c}{\textit{test-hard}} \\
\cmidrule(lr){2-4}\cmidrule(lr){5-6}
Model & CER $\downarrow$ & SIM $\uparrow$ & UTMOS $\uparrow$ & CER $\downarrow$ & SIM $\uparrow$ \\
\midrule
Ground truth & 1.25 & 0.755 & 2.78 & -- & -- \\
\midrule
MaskGCT & 2.40 & 0.773 & 2.63 & 10.27 & 0.748 \\
F5-TTS & 1.53 & 0.750 & 2.93 & 8.67 & 0.713 \\
Qwen3-TTS-1.7B & 1.22 & 0.770 & -- & 6.76 & 0.748 \\
CosyVoice3 & 1.14 & 0.778 & \textbf{3.32} & \textbf{6.08} & \underline{0.758} \\
IndexTTS2 & 1.05 & 0.764 & 3.00 & 7.12 & 0.755 \\
Fish Audio S2 & 1.04 & 0.738 & -- & 10.15 & 0.701 \\
Audio8-TTS & 1.03 & 0.745 & -- & 12.80 & 0.702 \\
FireRedTTS3 & 1.01 & \textbf{0.809} & -- & \underline{6.50} & \textbf{0.784} \\
VoxCPM & 0.99 & 0.772 & 2.94 & 8.87 & 0.730 \\
VoxCPM2 & \underline{0.97} & \underline{0.795} & -- & 8.13 & 0.753 \\
OmniVoice & \textbf{0.84} & 0.777 & \underline{3.11} & -- & -- \\
\midrule
VoXtream3 & 1.52 & 0.768 & 3.04 & 6.88 & 0.745 \\
\bottomrule
\end{tabular}
\end{table}

In Chinese (Table~\ref{tab:chinese}) VoXtream3 has a CER of 1.52\% on \textit{test-zh}.
This is ahead of MaskGCT and level with F5-TTS, but behind the strongest systems, which
reach 1\% and below. Those systems are trained on much more Chinese speech than the 23.5k
hours of Mandarin VoXtream3 has seen. On \textit{test-hard}, which has tongue twisters
and repeated words, its CER of 6.88\% is the fourth lowest, after CosyVoice3,
FireRedTTS3 and Qwen3-TTS.

\subsection{Multilingual evaluation}

\begin{table}[!tbp]
\caption{MiniMax multilingual test set (24 languages): average WER/CER (\%) with and
without Cantonese, number of languages in which a system has the lowest error rate of
the six, and average speaker similarity (SIM). Per-language results are in
Table~\ref{tab:minimax_full}. \textbf{Bold}: best, \underline{underline}: second best.}
\label{tab:minimax}
\centering
\small
\begin{tabular}{lcccc}
\toprule
 & \multicolumn{3}{c}{WER/CER $\downarrow$} & \\
\cmidrule(lr){2-4}
Model & All 24 & w/o Cantonese & \# best $\uparrow$ & SIM $\uparrow$ \\
\midrule
VoxCPM2 & 6.79 & 5.40 & 3 & 0.823 \\
Audio8-TTS & 5.89 & 4.79 & 0 & 0.754 \\
Fish Audio S2 & 4.40 & 3.26 & \textbf{6} & 0.780 \\
FireRedTTS3 & 3.75 & \underline{2.16} & 4 & \textbf{0.848} \\
OmniVoice & \textbf{2.85} & 2.20 & \underline{5} & \underline{0.830} \\
\midrule
VoXtream3 & \underline{2.97} & \textbf{2.03} & \textbf{6} & 0.810 \\
\bottomrule
\end{tabular}
\end{table}

\paragraph{MiniMax test set.} Table~\ref{tab:minimax} gives the averages over the 24
languages of the MiniMax test set and Table~\ref{tab:minimax_full} the results per
language. VoXtream3 has an average error rate of 2.97\%, second to OmniVoice (2.85\%).
The difference comes from Cantonese, where every system has an error rate above 17\%.
\citet{zhu2026omnivoice} attribute these errors to Whisper rather than to the speech:
with another recognizer the error rate of OmniVoice in Cantonese falls from 17.7\% to
2.3\%. Without Cantonese, VoXtream3 has the lowest average (2.03\%). It has the lowest
error rate of the six systems in six languages, as many as Fish Audio S2, and the second
lowest in seven more. Its speaker similarity (0.810) is below that of FireRedTTS3, OmniVoice and VoxCPM2 and
above that of Fish Audio S2 and Audio8-TTS.

\begin{table}[!tbp]
\caption{CV3-Eval multilingual voice cloning: CER (zh, ja, ko) and WER (other
languages) in \%. Baseline results are taken from the reports listed in
Appendix~\ref{app:provenance}. \textbf{Bold}: best, \underline{underline}: second best.}
\label{tab:cv3_multilingual}
\centering
\small
\setlength{\tabcolsep}{4pt}
\resizebox{\textwidth}{!}{%
\begin{tabular}{lcccccccccc}
\toprule
Model & zh & en & ja & ko & de & es & fr & it & ru & Avg. \\
\midrule
CosyVoice3-0.5B & 3.89 & 5.24 & 10.4 & 12.8 & 7.41 & 4.25 & 12.9 & 6.68 & 6.77 & 7.82 \\
MOSS-TTS & 4.42 & 4.92 & 10.72 & 6.33 & 4.70 & 4.36 & 11.17 & 5.46 & 6.37 & 6.49 \\
VoxCPM2 & 3.55 & 6.21 & 5.88 & 9.95 & 5.48 & 4.17 & 10.3 & 4.42 & 5.97 & 6.21 \\
Qwen3-TTS-1.7B & \underline{3.09} & 3.67 & 6.48 & 5.64 & \underline{3.31} & 3.22 & 9.05 & 4.01 & 7.40 & 5.10 \\
Audio8-TTS & \textbf{1.81} & \textbf{2.91} & 7.51 & 4.80 & \textbf{3.20} & 3.39 & \underline{7.94} & 4.93 & 7.26 & 4.86 \\
Qwen-Audio-3.0-TTS & 3.35 & 4.25 & \textbf{4.78} & \underline{4.30} & 4.00 & 3.08 & 9.77 & \underline{3.82} & \textbf{4.68} & \underline{4.67} \\
Fish Audio S2 & 3.60 & \underline{3.49} & 5.14 & \textbf{4.11} & 3.61 & \underline{2.97} & 8.60 & 4.23 & \underline{4.70} & \textbf{4.49} \\
\midrule
VoXtream3 & 4.28 & 4.00 & \underline{5.09} & 5.12 & 4.17 & \textbf{2.78} & \textbf{6.62} & \textbf{3.51} & 4.87 & \textbf{4.49} \\
\bottomrule
\end{tabular}}
\end{table}

\paragraph{CV3-Eval.} On the multilingual subset of CV3-Eval
(Table~\ref{tab:cv3_multilingual}) VoXtream3 shares the lowest average error rate
(4.49\%) with Fish Audio S2, a model ten times its size. It is the best system in
Spanish, French and Italian and the second best in Japanese.

\begin{table}[!tbp]
\caption{CV3-Eval cross-lingual voice cloning: CER (to zh, ja, ko) and WER (to en) in
\%. The upper header is the target language, the lower one the language of the prompt;
Avg.\ is the mean over the 12 directions. Baseline results are those of the reports of
CosyVoice3 \citep{du2025cosyvoice3}, for both of its sizes, Qwen3-TTS \citep{qwen3tts}
and Qwen-Audio-3.0-TTS \citep{qwenaudio3tts}. \textbf{Bold}: best,
\underline{underline}: second best.}
\label{tab:cv3_crosslingual}
\centering
\small
\setlength{\tabcolsep}{3.5pt}
\resizebox{\textwidth}{!}{%
\begin{tabular}{lccccccccccccc}
\toprule
 & \multicolumn{3}{c}{to zh} & \multicolumn{3}{c}{to en} & \multicolumn{3}{c}{to ja} & \multicolumn{3}{c}{to ko} & \\
\cmidrule(lr){2-4}\cmidrule(lr){5-7}\cmidrule(lr){8-10}\cmidrule(lr){11-13}
Model & en & ja & ko & zh & ja & ko & zh & en & ko & zh & en & ja & Avg. \\
\midrule
CosyVoice3-0.5B & 8.48 & 6.86 & 5.24 & 4.99 & 6.83 & 5.86 & 18.3 & 16.8 & 4.99 & 41.0 & 20.4 & 12.8 & 12.71 \\
CosyVoice3-1.5B & 8.01 & 6.78 & 3.30 & 4.32 & 5.39 & 5.94 & 13.7 & 13.4 & 4.19 & 31.6 & 14.0 & 10.5 & 10.09 \\
Qwen3-TTS-1.7B & \textbf{4.77} & \underline{3.43} & \textbf{1.08} & \underline{2.77} & \textbf{3.04} & \textbf{3.09} & 8.40 & 7.21 & 3.67 & \underline{4.82} & \underline{5.14} & \underline{5.59} & \underline{4.42} \\
Qwen-Audio-3.0-TTS & \underline{5.23} & \textbf{3.29} & \underline{1.09} & \textbf{2.40} & \underline{3.15} & \underline{3.54} & \textbf{6.53} & \textbf{6.66} & \underline{2.98} & \textbf{4.27} & \textbf{4.34} & \textbf{5.15} & \textbf{4.05} \\
\midrule
VoXtream3 & 7.23 & 5.61 & 1.63 & 4.49 & 4.85 & 4.89 & \underline{6.89} & \underline{6.85} & \textbf{2.74} & 5.90 & 6.21 & 7.78 & 5.42 \\
\bottomrule
\end{tabular}}
\end{table}

In cross-lingual cloning (Table~\ref{tab:cv3_crosslingual}), where the prompt and the
text are in different languages, VoXtream3 has the lowest error rate when cloning a
Korean voice into Japanese and the second lowest from Chinese and from English into
Japanese. Its average of 5.42\% is less than half that of CosyVoice3-0.5B (12.71\%) and
about half that of CosyVoice3-1.5B (10.09\%), and behind the two Qwen models. Masking the text
of the prompt, which makes the prompt language-independent, is what allows this without
any cross-lingual training data.

\begin{table}[!tbp]
\caption{Hard subsets of CV3-Eval: WER/CER (\%), speaker similarity (SIM) and DNSMOS.
Baseline results are taken from the reports listed in Appendix~\ref{app:provenance}.
\textbf{Bold}: best, \underline{underline}: second best.}
\label{tab:cv3_hard}
\centering
\small
\setlength{\tabcolsep}{5pt}
\begin{tabular}{lcccccc}
\toprule
 & \multicolumn{3}{c}{\textit{hard-en}} & \multicolumn{3}{c}{\textit{hard-zh}} \\
\cmidrule(lr){2-4}\cmidrule(lr){5-7}
Model & WER $\downarrow$ & SIM $\uparrow$ & DNSMOS $\uparrow$ & CER $\downarrow$ & SIM $\uparrow$ & DNSMOS $\uparrow$ \\
\midrule
OpenAudio-s1-mini & 12.4 & 0.557 & 3.89 & 18.1 & 0.582 & 3.77 \\
HiggsAudio-v2 & 10.3 & 0.618 & 3.68 & 41.0 & 0.602 & 3.39 \\
CosyVoice3-0.5B & 9.04 & \underline{0.759} & \underline{3.92} & 14.15 & \underline{0.786} & 3.75 \\
IndexTTS2 & 8.78 & 0.745 & 3.80 & 12.8 & 0.746 & 3.65 \\
LongCat-AudioDiT-3.5B & 8.50 & 0.739 & 3.84 & 9.24 & 0.728 & 3.75 \\
VoxCPM & 7.89 & 0.643 & 3.74 & 12.9 & 0.661 & 3.59 \\
VoxCPM2 & 7.48 & 0.670 & 3.73 & \underline{8.10} & 0.699 & 3.63 \\
Qwen-Audio-3.0-TTS & 6.71 & \textbf{0.766} & \textbf{4.04} & \textbf{7.44} & \textbf{0.787} & \textbf{3.93} \\
Qwen3-TTS-1.7B & \underline{6.53} & 0.661 & 3.88 & 11.24 & 0.691 & \underline{3.79} \\
\midrule
VoXtream3 & \textbf{5.84} & 0.706 & 3.81 & 8.81 & 0.717 & 3.70 \\
\bottomrule
\end{tabular}
\end{table}

On the hard subsets (Table~\ref{tab:cv3_hard}) VoXtream3 has the lowest WER in English
(5.84\%) and the third-lowest CER in Chinese (8.81\%).

\begin{table}[!tbp]
\caption{FLEURS-Multilingual-102, the 72 languages supported by VoXtream3: average
speaker similarity (SIM), average CER (\%) and the number of languages with a CER of
at most 5\% and 10\%. Per-language results are in
Table~\ref{tab:fleurs_per_language}. \textbf{Bold}: best system.}
\label{tab:fleurs}
\centering
\small
\begin{tabular}{lcccc}
\toprule
Model & SIM $\uparrow$ & CER $\downarrow$ & CER $\le$ 5\% $\uparrow$ & CER $\le$ 10\% $\uparrow$ \\
\midrule
Ground truth & -- & 4.44 & 60 & 68 \\
\midrule
OmniVoice & 0.788$^{\ast}$ & 3.21 & 64 & 70 \\
VoXtream3 & \textbf{0.789} & \textbf{3.17} & \textbf{66} & \textbf{71} \\
\bottomrule
\end{tabular}

\vspace{2pt}
{\footnotesize $^{\ast}$ Over all 102 languages; \citet{zhu2026omnivoice} report no
per-language similarity.}
\end{table}

\paragraph{FLEURS.} Table~\ref{tab:fleurs} summarizes the results on the 72 languages of
FLEURS-Multilingual-102 that VoXtream3 supports, and Table~\ref{tab:fleurs_per_language}
gives them per language. The average CER of VoXtream3 is 3.17\%, on par with OmniVoice
on the same languages (3.21\%) and below that of the references themselves (4.44\%).
Its CER is at most 5\% in 66 languages and at most 10\% in 71; only Cantonese exceeds
10\% (13.59\%, where the references have 11.01\%). Per language, OmniVoice has the
lower CER in 52 languages and VoXtream3 in 20, and the averages are moved by Urdu, which
\citet{zhu2026omnivoice} score in Latin script: without Urdu they are 2.85\% for
OmniVoice and 3.16\% for VoXtream3. Low-resource languages are not systematically
worse: Irish, with 10.4 hours of training data, has a CER of 8.59\% where the
recordings have 17.56\%, and Afrikaans, with 13.5 hours, has 2.92\%.

\subsection{Streaming performance}

\begin{table}[!htbp]
\caption{Streaming performance: first-packet latency (FPL) and real-time factor (RTF).
Full-stream generation on the GPU, output streaming on the CPU. All systems were
measured by us on the same machines; the measurements of the baselines are those of the
VoXtream2.5 report \citep{torgashov2026voxtream25}. \textbf{Bold}: best.}
\label{tab:streaming}
\centering
\small
\begin{tabular}{lllcc}
\toprule
Model & Device & Precision & FPL (ms) $\downarrow$ & RTF $\downarrow$ \\
\midrule
CosyVoice3 & RTX 3090 & BF16 & 2201 & 0.381 \\
DSM-TTS \citep{zeghidour2025dsm} & RTX 3090 & BF16 & 277 & 0.272 \\
VoXtream & RTX 3090 & BF16 & 78 & 0.306 \\
VoXtream2 & RTX 3090 & BF16 & 74 & 0.256 \\
VoXtream3 & RTX 3090 & BF16 & \textbf{20} & \textbf{0.091} \\
\midrule
VoXtream3 & Apple M4, 1 core & INT8 & 204 & 0.247 \\
VoXtream3 & Apple M4, 2 cores & INT8 & 120 & 0.203 \\
\midrule
VoXtream3 & Intel i9-10920X, 1 core & INT8 & 364 & 0.672 \\
VoXtream3 & Intel i9-10920X, 2 cores & INT8 & 214 & 0.421 \\
\bottomrule
\end{tabular}
\end{table}

\begin{table}[!htbp]
\caption{Long-form generation on LibriSpeech-Long \textit{dev-clean}: WER (\%) and
speaker similarity to the prompt (SIM), overall and per 30\,s segment of the generated
audio. Baselines and ground truth are those of \citet{lim2026attentionbias}.
\textbf{Bold}: best, \underline{underline}: second best.}
\label{tab:longform}
\centering
\small
\setlength{\tabcolsep}{4pt}
\resizebox{\textwidth}{!}{%
\begin{tabular}{llcccccccc}
\toprule
 & & & \multicolumn{7}{c}{Segment (s)} \\
\cmidrule(lr){4-10}
Model & Metric & Overall & 0--30 & 30--60 & 60--90 & 90--120 & 120--150 & 150--180 & 180--210 \\
\midrule
\multirow{2}{*}{Ground truth} & WER $\downarrow$ & 1.86 & 1.73 & 1.62 & 1.93 & 1.99 & 1.78 & 1.66 & 2.18 \\
 & SIM $\uparrow$ & 0.832 & 0.849 & 0.837 & 0.834 & 0.834 & 0.831 & 0.832 & 0.826 \\
\midrule
\multirow{2}{*}{Qwen3-TTS-1.7B} & WER $\downarrow$ & \textbf{1.59} & \textbf{1.31} & \underline{1.38} & \underline{1.51} & \underline{1.62} & 2.30 & \underline{1.51} & 1.70 \\
 & SIM $\uparrow$ & 0.678 & \underline{0.780} & 0.716 & 0.674 & 0.644 & 0.615 & 0.588 & 0.560 \\
\addlinespace[2pt]
\multirow{2}{*}{MOSS-TTS-v1.5} & WER $\downarrow$ & 1.77 & \underline{1.33} & \textbf{1.25} & \textbf{1.42} & \textbf{1.57} & \textbf{1.49} & \textbf{1.36} & \textbf{1.34} \\
 & SIM $\uparrow$ & 0.709 & 0.757 & 0.726 & 0.707 & 0.698 & 0.690 & 0.687 & 0.679 \\
\addlinespace[2pt]
\multirow{2}{*}{VoXtream2 + attention bias} & WER $\downarrow$ & 3.58 & 3.42 & 3.42 & 3.84 & 3.64 & 3.63 & 3.39 & 3.96 \\
 & SIM $\uparrow$ & \underline{0.759} & 0.770 & \underline{0.766} & \underline{0.763} & \underline{0.761} & \underline{0.760} & \underline{0.756} & \underline{0.754} \\
\midrule
\multirow{2}{*}{VoXtream3} & WER $\downarrow$ & \underline{1.63} & 1.36 & 1.47 & 1.72 & 1.79 & \underline{1.86} & 1.64 & \underline{1.67} \\
 & SIM $\uparrow$ & \textbf{0.811} & \textbf{0.817} & \textbf{0.810} & \textbf{0.817} & \textbf{0.813} & \textbf{0.811} & \textbf{0.812} & \textbf{0.806} \\
\bottomrule
\end{tabular}}
\end{table}

Table~\ref{tab:streaming} shows the streaming performance. On an RTX 3090, VoXtream3
generates speech with an RTF of 0.091, 11 times faster than real time, and delivers the
first audio 20\,ms after the first word, in full-stream mode. This is almost three times
faster than VoXtream2 and less than a third of its latency, with twice as many
codebooks per frame; the difference is the hybrid head, which replaces 15 steps of a
four-layer Depth Transformer by three steps of a two-layer one and one MLP.

With 8-bit weights, VoXtream3 runs four times faster than real time on a single core of
an Apple M4 (RTF 0.247) with a latency of about 200\,ms, and faster than real time on a
single core of an Intel i9-10920X (RTF 0.672). According to objective metrics, the
speech quality of the 8-bit model is nearly the same as that of the bfloat16 model.

\subsection{Long-form generation}

Table~\ref{tab:longform} shows the results on LibriSpeech-Long, where a model has to
speak for up to four minutes, far beyond the 50\,s attention window it was trained
with. VoXtream3 has an overall WER of 1.63\%, second to Qwen3-TTS (1.59\%) and below
that of the recordings (1.86\%), and its WER stays between 1.4\% and 1.9\% in every
30\,s segment. Its speaker similarity is the highest in every segment and almost
constant, from 0.817 in the first 30 seconds to 0.806 after three minutes. The
baselines lose much more: Qwen3-TTS falls from 0.780 to 0.560 and MOSS-TTS from 0.757 to
0.679. Compared with VoXtream2 with the attention bias of \citet{lim2026attentionbias},
VoXtream3 more than halves the WER (1.63\% against 3.58\%) and raises the similarity
from 0.759 to 0.811.

\section{Limitations}

VoXtream3 depends on its text front ends: a word that the phonemizer reads wrongly is
spoken wrongly, and the quality of eSpeak~NG differs between languages. The data
pipeline, with two aligners and two filters, is more complex than that of a model that
reads raw text. In Chinese the model is behind systems trained on far more Chinese
speech. Finally, we report objective metrics only and have not run listening tests. These
metrics capture prosody poorly, and its naturalness may differ between languages,
especially those with little training data.

\section{Conclusion}

VoXtream3 shows that a multilingual zero-shot TTS model does not have to be large, slow
or data-hungry. A hybrid head that predicts three codebooks autoregressively and the
latent of the other 28 in one step makes a 32-codebook frame cheap enough for an RTF
below 0.1 on a consumer GPU and for real-time synthesis on one CPU core. A decomposed
IPA vocabulary of 157 roots, shared by all languages and combined with a language
embedding, lets a model of 0.47B parameters learn 80 languages from 103.3k hours, with
intelligibility on par with systems that are several times larger and trained on five
to a hundred times more speech. The model keeps the full-stream operation and the
speaking-rate control of its predecessors, and speaks for minutes without losing the
prompt's voice.

\flushfloats

\begin{ack}
This work was partially supported by the Wallenberg AI, Autonomous Systems and Software
Program (WASP) funded by the Knut and Alice Wallenberg Foundation (KAW). Computations
were enabled by the Berzelius resource provided by KAW at the National Supercomputer
Centre.
\end{ack}

\bibliographystyle{unsrtnat}
\bibliography{references,datasets}

\appendix
\section{Training data}
\label{app:data}

Table~\ref{tab:sources} lists the 25 corpora of the training set with the hours that
remain after our filters, and Table~\ref{tab:languages} the 80 languages. All corpora
are public. Because disk space and compute were limited, we did not use every corpus in
full: of Emilia we took the English, German, French, Japanese and Korean parts and 581
of the 920 shards of the Mandarin part, and from several large corpora we selected the
best hours per language by automatic scores (predicted MOS, signal-to-noise ratio, or
the error rate of an ASR model against the transcript), as the last column of
Table~\ref{tab:sources} says. The transcript and alignment filters of
Section~\ref{sec:data} were then applied to everything.

Several corpora are released for non-commercial use only (Emilia, viVoice,
WorldSpeech, Nord-Parl-TTS, FeruzaSpeech and SASPEECH), which restricts the use of a
model trained on them accordingly.

\begin{table}[p]
\caption{Training corpora. Lang.: the language, or the number of languages, we use
from the corpus; Hours: speech in the training set after filtering; Selection: what
was taken from the corpus before filtering. The names link to the data.}
\label{tab:sources}
\centering
\setlength{\tabcolsep}{4pt}
\resizebox{\textwidth}{!}{%
\begin{tabular}{llcrlll}
\toprule
 & Corpus & Lang. & Hours & Speech & License & Selection \\
\midrule
AK & \href{https://huggingface.co/datasets/the-cramer-project/Akylai_voice_dataset_mk4_Base}{AkylAI} \citep{ds_akylai} & \texttt{ky} & 15.8 & studio, read & Apache 2.0 & all \\
AM & \href{https://huggingface.co/datasets/hayuLabs/amharic-tts-clean}{Amharic TTS Clean}$^{\dagger}$ \citep{ds_amharic_tts} & \texttt{am} & 57.2 & read & n/a$^{\ddagger}$ & all \\
CA & \href{https://huggingface.co/datasets/MBZUAI/ClArTTS}{ClArTTS} \citep{ds_clartts} & \texttt{ar} & 10.8 & audiobook & CC BY 4.0 & all \\
CM & \href{https://huggingface.co/datasets/ylacombe/cml-tts}{CML-TTS} \citep{ds_cml_tts} & 7 & 2{,}935 & audiobooks & CC BY 4.0 & all \\
CV & \href{https://huggingface.co/datasets/sarulab-speech/commonvoice22_sidon}{Common Voice 22}$^{\dagger}$ \citep{ds_common_voice} & 71 & 8{,}612 & crowdsourced, read & CC0 1.0 & \textit{train} and \textit{other} splits \\
CO & \href{https://huggingface.co/datasets/CoRal-project/coral-tts}{CoRal-TTS} \citep{ds_coral_tts} & \texttt{da} & 27.0 & studio, read & CC0 1.0 & all \\
DI & \href{https://huggingface.co/datasets/langswap/dialogs-ru-emotional-conversations}{Dialogs} \citep{ds_dialogs} & \texttt{ru} & 14.9 & acted dialogue & OpenRAIL & all \\
EM & \href{https://huggingface.co/datasets/amphion/Emilia-Dataset}{Emilia} \citep{ds_emilia} & 6 & 66{,}709 & in the wild & CC BY-NC 4.0 & six languages; 581 of 920 Mandarin shards \\
ES & \href{https://huggingface.co/datasets/disco-eth/EuroSpeech-24kHz}{EuroSpeech}$^{\dagger}$ \citep{ds_eurospeech} & 15 & 1{,}250 & parliamentary & MIT$^{\S}$ & 200\,h per language by ASR error, then the better half by DNSMOS \\
FE & \href{https://huggingface.co/datasets/k2speech/FeruzaSpeech}{FeruzaSpeech}$^{\dagger}$ \citep{ds_feruzaspeech} & \texttt{uz} & 40.2 & read & non-commercial & all \\
FL & \href{https://huggingface.co/datasets/google/fleurs-r}{FLEURS-R} \citep{ds_fleurs_r} & 71 & 417 & read & CC BY 4.0 & \textit{train} split \\
HT & \href{https://huggingface.co/datasets/nvidia/hifitts-2}{HiFiTTS-2} \citep{ds_hifitts2} & \texttt{en} & 14{,}470 & audiobooks & CC BY 4.0 & 22\,kHz subset, WER $\le$ 10\% \\
IV & \href{https://huggingface.co/datasets/ai4bharat/indicvoices_r}{IndicVoices-R} \citep{ds_indicvoices_r} & 13 & 988 & extempore, read & CC BY 4.0 & 13 of 22 languages \\
KZ & \href{https://huggingface.co/datasets/issai/KazakhTTS}{KazakhTTS2} \citep{ds_kazakhtts2} & \texttt{kk} & 93.2 & studio, read & CC BY 4.0 & 20\,h per speaker at random \\
MA & \href{https://huggingface.co/datasets/MahtaFetrat/Mana-TTS}{ManaTTS} \citep{ds_manatts} & \texttt{fa} & 47.6 & read & CC0 1.0 & 50 of 114\,h by ASR error \\
NP & \href{https://huggingface.co/datasets/Aalto-Speech-Synthesis/Nord-Parl-TTS}{Nord-Parl-TTS} \citep{ds_nord_parl_tts} & \texttt{fi} \texttt{sv} & 2{,}729 & parliamentary & CC BY-NC-ND 4.0 & 500\,h (fi) and 2{,}500\,h (sv) by DNSMOS and ASR error \\
OS & \href{https://www.openslr.org/32/}{OpenSLR 32} \citep{ds_openslr32} & \texttt{af} & 3.1 & read & CC BY-SA 4.0 & Afrikaans \\
RA & \href{https://huggingface.co/datasets/ai4bharat/Rasa}{Rasa} \citep{ds_rasa} & 4 & 173 & studio, expressive & CC BY 4.0 & four languages \\
SA & \href{https://www.openslr.org/134/}{SASPEECH} \citep{ds_saspeech} & \texttt{he} & 17.8 & studio, read & non-commercial & all \\
TT & \href{https://huggingface.co/datasets/issai/TatarTTS}{TatarTTS} \citep{ds_tatartts} & \texttt{tt} & 58.4 & studio, read & MIT & all \\
VV & \href{https://huggingface.co/datasets/capleaf/viVoice}{viVoice} \citep{ds_vivoice} & \texttt{vi} & 943 & in the wild & CC BY-NC-SA 4.0 & all \\
WX & \href{https://huggingface.co/datasets/google/WaxalNLP}{WAXAL} \citep{ds_waxal} & \texttt{am} \texttt{om} \texttt{ti} & 412 & natural speech & CC BY-SA 4.0 & three languages \\
WB & \href{https://huggingface.co/datasets/TeraTTS/webinars}{Webinars} \citep{ds_webinars} & \texttt{ru} & 1{,}702 & spontaneous & MIT & all \\
WS & \href{https://huggingface.co/datasets/disco-eth/WorldSpeech}{WorldSpeech} \citep{ds_worldspeech} & 23 & 1{,}153 & parliament, broadcast & CC BY-NC 4.0 & CER $\le$ 15\%, then 100\,h per language by SNR and DNSMOS \\
YO & \href{https://huggingface.co/datasets/NCSpeech/YO-CPT-ru}{YO-CPT-ru} \citep{ds_yo_cpt_ru} & \texttt{ru} & 408 & in the wild & CC BY 4.0 & 500\,h by MOS and length \\
\bottomrule
\end{tabular}}

\vspace{2pt}
\begin{minipage}{\textwidth}
\footnotesize $^{\dagger}$ Restored to full band with Sidon \citep{nakata2026sidon}: by
us for the corpora that exist at 16\,kHz (for EuroSpeech, the Ukrainian part), and by
the release we use for Common Voice. $^{\ddagger}$ The dataset card was not publicly
accessible at the time of writing. $^{\S}$ In addition to the terms of the individual
parliaments.
\end{minipage}
\end{table}

\begin{table}[p]
\caption{The 80 languages of VoXtream3 with their hours of training data. G2P: the
text front end (Section~\ref{sec:text}). Aligner: the word aligner, Seamless (S) or MMS
(M). Corpora: the abbreviations of Table~\ref{tab:sources}.}
\label{tab:languages}
\centering
\setlength{\tabcolsep}{3pt}
\resizebox{\textwidth}{!}{%
\begin{tabular}{llrlllllrlll}
\toprule
Language & Code & Hours & G2P & Aligner & Corpora & Language & Code & Hours & G2P & Aligner & Corpora \\
\midrule
Afrikaans & \texttt{af} & 13.5 & eSpeak & M & CV FL OS WS & Kyrgyz & \texttt{ky} & 25.3 & eSpeak & M & AK CV FL \\
Albanian & \texttt{sq} & 88.2 & eSpeak & M & CV WS & Latvian & \texttt{lv} & 125 & eSpeak & M & CV ES FL \\
Amharic & \texttt{am} & 176 & eSpeak & M & AM CV FL WS WX & Lithuanian & \texttt{lt} & 93.4 & eSpeak & M & CV ES FL \\
Arabic & \texttt{ar} & 69.2 & CATT+eSpeak & S & CA CV FL & Macedonian & \texttt{mk} & 29.3 & eSpeak & M & CV FL \\
Armenian & \texttt{hy} & 123 & eSpeak & M & CV FL WS & Malay & \texttt{ms} & 93.5 & eSpeak & M & FL WS \\
Assamese & \texttt{as} & 172 & eSpeak & M & CV FL IV & Malayalam & \texttt{ml} & 93.5 & eSpeak & M & CV FL IV WS \\
Azerbaijani & \texttt{az} & 84.3 & eSpeak & M & CV FL WS & Maltese & \texttt{mt} & 101 & Epitran & S & CV ES FL \\
Bashkir & \texttt{ba} & 105 & eSpeak & M & CV & Mandarin & \texttt{cmn} & 23{,}546 & pypinyin & S & EM FL \\
Basque & \texttt{eu} & 245 & eSpeak & M & CV & Maori & \texttt{mi} & 12.6 & eSpeak & M & FL WS \\
Belarusian & \texttt{be} & 365 & eSpeak & M & CV FL & Marathi & \texttt{mr} & 132 & eSpeak & M & CV FL IV WS \\
Bengali & \texttt{bn} & 895 & eSpeak & S & CV FL IV & Mongolian & \texttt{mn} & 155 & Epitran & M & CV FL WS \\
Bosnian & \texttt{bs} & 92.0 & eSpeak & M & ES FL & Nepali & \texttt{ne} & 105 & eSpeak & M & CV FL IV \\
Bulgarian & \texttt{bg} & 96.4 & eSpeak & M & CV ES FL & Norwegian Bokm{\aa}l & \texttt{nb} & 91.9 & eSpeak & M & CV ES FL \\
Cantonese & \texttt{yue} & 93.6 & ToJyutping & M & CV FL & Odia & \texttt{or} & 90.4 & eSpeak & M & CV FL IV \\
Catalan & \texttt{ca} & 1{,}382 & eSpeak & S & CV FL & Oromo & \texttt{om} & 169 & eSpeak & M & FL WS WX \\
Croatian & \texttt{hr} & 85.4 & eSpeak & M & ES FL & Persian & \texttt{fa} & 107 & eSpeak & S & CV FL MA WS \\
Czech & \texttt{cs} & 159 & eSpeak & S & CV FL & Polish & \texttt{pl} & 160 & eSpeak & S & CM CV FL WS \\
Danish & \texttt{da} & 115 & eSpeak & S & CO CV ES FL & Portuguese & \texttt{pt} & 197 & eSpeak & S & CM CV ES FL \\
Dutch & \texttt{nl} & 723 & eSpeak & S & CM CV FL & Punjabi & \texttt{pa} & 115 & eSpeak & M & CV FL IV RA \\
English & \texttt{en} & 53{,}772 & eSpeak & S & EM HT & Romanian & \texttt{ro} & 110 & eSpeak & S & CV FL WS \\
Estonian & \texttt{et} & 97.2 & eSpeak & S & CV ES FL & Russian & \texttt{ru} & 2{,}174 & eSpeak & S & CV DI FL WB YO \\
Finnish & \texttt{fi} & 476 & eSpeak & S & CV FL NP & Serbian & \texttt{sr} & 97.9 & eSpeak & M & CV ES FL \\
French & \texttt{fr} & 1{,}869 & eSpeak & S & CM CV EM FL & Sindhi & \texttt{sd} & 72.1 & eSpeak & M & CV FL RA \\
Georgian & \texttt{ka} & 183 & eSpeak & M & CV FL & Slovak & \texttt{sk} & 91.2 & eSpeak & S & CV ES FL \\
German & \texttt{de} & 3{,}461 & eSpeak & S & CM CV EM FL & Slovenian & \texttt{sl} & 93.6 & eSpeak & M & CV ES FL \\
Greek & \texttt{el} & 97.8 & eSpeak & M & CV FL WS & Spanish & \texttt{es} & 1{,}843 & eSpeak & S & CM CV FL \\
Guarani & \texttt{gn} & 18.2 & eSpeak & M & CV & Swahili & \texttt{sw} & 436 & eSpeak & S & CV FL \\
Gujarati & \texttt{gu} & 64.9 & eSpeak & M & FL IV RA WS & Swedish & \texttt{sv} & 2{,}281 & eSpeak & S & CV FL NP \\
Hebrew & \texttt{he} & 51.1 & renikud & M & CV FL SA WS & Tamil & \texttt{ta} & 307 & eSpeak & S & CV FL IV \\
Hindi & \texttt{hi} & 170 & eSpeak & S & CV FL IV WS & Tatar & \texttt{tt} & 65.2 & eSpeak & M & CV TT \\
Hungarian & \texttt{hu} & 103 & eSpeak & M & CV FL & Telugu & \texttt{te} & 131 & eSpeak & S & CV FL IV \\
Icelandic & \texttt{is} & 88.5 & eSpeak & M & CV ES FL & Thai & \texttt{th} & 181 & thaig2p & S & CV FL \\
Indonesian & \texttt{id} & 115 & eSpeak & S & CV FL WS & Tigrinya & \texttt{ti} & 150 & eSpeak & M & CV WS WX \\
Irish & \texttt{ga} & 10.4 & eSpeak & M & CV FL & Turkish & \texttt{tr} & 114 & eSpeak & S & CV FL WS \\
Italian & \texttt{it} & 329 & eSpeak & S & CM CV FL & Ukrainian & \texttt{uk} & 113 & eSpeak & S & CV ES FL \\
Japanese & \texttt{ja} & 1{,}610 & Open JTalk & S & CV EM FL & Urdu & \texttt{ur} & 224 & eSpeak & S & CV FL IV \\
Kannada & \texttt{kn} & 107 & eSpeak & S & FL IV RA WS & Uyghur & \texttt{ug} & 154 & eSpeak & M & CV \\
Kazakh & \texttt{kk} & 147 & eSpeak & M & CV FL KZ WS & Uzbek & \texttt{uz} & 188 & eSpeak & S & CV FE FL \\
Korean & \texttt{ko} & 158 & eSpeak & S & CV EM FL & Vietnamese & \texttt{vi} & 954 & eSpeak & S & CV FL VV \\
Kurdish (Kurmanji) & \texttt{ku} & 21.8 & eSpeak & M & CV & Welsh & \texttt{cy} & 33.3 & eSpeak & S & CV FL \\
\bottomrule
\end{tabular}}
\end{table}

\section{Separation of training and test data}
\label{app:overlap}

Two of our training corpora are also what the multilingual test sets are made of.
FLEURS-Multilingual-102 is drawn from the \textit{dev} and \textit{test} splits of
FLEURS, of which FLEURS-R is the restored release; the prompts of the MiniMax test set
are Common Voice clips; and CV3-Eval contains sentences and recordings of Common Voice.
Before training we therefore searched FLEURS-R and Common Voice for the material of
these test sets and of Seed-TTS-Eval and removed what we found, about 220 hours in all.

\paragraph{FLEURS.} Of FLEURS-R we train on the \textit{train} split only (417 hours).
The \textit{dev} and \textit{test} splits, 76{,}788 utterances, are not used.

\paragraph{MiniMax test set.} We searched Common Voice for the 48 prompts of this set in
two ways. By the file identifier of the clip, 31 prompt recordings were found in the
\textit{train} and \textit{other} splits we train on. Independently of the identifiers,
every prompt was embedded with the speaker encoder of our pipeline (ReDimNet2) and
compared with the speaker embeddings of all training utterances of its language. We
removed all utterances of the speakers of the recordings found, of every speaker
whose utterances have an average cosine similarity of 0.55 or more to a prompt, and
every single utterance with a similarity of 0.70 or more. The model has therefore seen
neither the prompt recordings nor the speakers of this test set.

\paragraph{CV3-Eval.} The benchmark distributes its prompts under new names, so a
prompt recording was identified by its transcript together with its speaker embedding
(a training utterance with the same text and a similarity of 0.70 or more), and all
utterances of the speakers found in this way were removed. In total, 18{,}341
utterances were removed as those of prompt speakers of the two test sets.

\paragraph{Sentences.} Sentences of Common Voice recur across its splits, read by
different speakers, and many target sentences of CV3-Eval are among them. We removed
every utterance of the two corpora whose transcript is the text of a test item or of a
prompt of any test set, whoever reads it: 11{,}174 utterances. Texts are compared by
their letters and digits alone. Texts of one or two words (e.g. ``no'') are exempt, since
Common Voice has thousands of recordings of such words.

\section{Sources of the baseline results}
\label{app:provenance}

Unless stated otherwise, the results of VoXtream3 and VoXtream2 were obtained by us and
those of the other systems are taken from the literature, as follows.

\paragraph{Table~\ref{tab:models}.} The size of Fish Audio S2 and VoxCPM2 is counted
from the released checkpoints in the Audio8-TTS report \citep{audio8tts}; that of
Audio8-TTS is its autoregressive decoder; those of Qwen3-TTS and FireRedTTS3 (language
model only) are given by their developers. Those of CosyVoice3-0.5B (its language model
of 0.5B and its flow-matching model of 0.3B) and of OmniVoice are counted by us from the
released checkpoints, without the speech tokenizer and the vocoder; with them, the
OmniVoice report \citep{zhu2026omnivoice} gives 1.1B and 0.8B. The size of VoXtream3 is
the full model without the Mimi codec and the speaker encoder.

\paragraph{Table~\ref{tab:english}.} The baselines and the ground truth are those of
the OmniVoice report \citep{zhu2026omnivoice}, which evaluates all systems from their
official checkpoints. LibriSpeech-PC uses the 1{,}127 cross-sentence samples of the
F5-TTS protocol. Systems whose reports give \textit{test-en} only are not listed.

\paragraph{Table~\ref{tab:chinese}.} On \textit{test-zh}, the results of MaskGCT,
F5-TTS, CosyVoice3, IndexTTS2, VoxCPM, OmniVoice and the ground truth are those of the
OmniVoice report; FireRedTTS3 \citep{fireredtts3}, VoxCPM2 \citep{voxcpm2} and
Audio8-TTS are listed with the results of their own reports; Qwen3-TTS-1.7B
(Qwen3-TTS-12Hz-1.7B-Base) as listed in the VoxCPM2 and FireRedTTS3 reports; and Fish
Audio S2 \citep{fishaudios2} with the re-evaluation of the Audio8-TTS report, because
its own report uses another text normalization. On \textit{test-hard}, the results of
CosyVoice3-0.5B, MaskGCT and F5-TTS are those of the CosyVoice3 report
\citep{du2025cosyvoice3}, those of IndexTTS2 \citep{zhou2025indextts2} and VoxCPM
those of the VoxCPM report \citep{zhou2025voxcpm}, and the others as for
\textit{test-zh}; OmniVoice reports no result on \textit{test-hard}.

\paragraph{Tables~\ref{tab:minimax} and~\ref{tab:minimax_full}.} VoxCPM2, Fish Audio S2
and FireRedTTS3 as listed in the FireRedTTS3 report; OmniVoice and Audio8-TTS from
their own reports. The error rate is the CER for Arabic, Cantonese, Chinese, Greek,
Hindi, Japanese, Korean, Thai and Vietnamese and the WER elsewhere.

\paragraph{Table~\ref{tab:cv3_multilingual}.} CosyVoice3, MOSS-TTS \citep{mosstts},
Qwen-Audio-3.0-TTS \citep{qwenaudio3tts} and Audio8-TTS from their own reports; VoxCPM2
and Qwen3-TTS-1.7B as evaluated in the Qwen-Audio-3.0-TTS report; Fish Audio S2 as
re-evaluated in the Audio8-TTS report. Only systems with results in all nine languages
are listed.

\paragraph{Table~\ref{tab:cv3_hard}.} CosyVoice3-0.5B, VoxCPM and Qwen-Audio-3.0-TTS
from their own reports; OpenAudio-s1-mini \citep{openaudios1}, IndexTTS2 and
HiggsAudio-v2 \citep{higgsaudio2} as evaluated in the VoxCPM report; Qwen3-TTS-1.7B,
LongCat-AudioDiT \citep{longcataudiodit} and VoxCPM2 as evaluated in the
Qwen-Audio-3.0-TTS report.

\paragraph{Tables~\ref{tab:fleurs} and~\ref{tab:fleurs_per_language}.} The ground-truth
and OmniVoice values are averaged over the 72 languages from the per-language results
of the OmniVoice report, which gives a CER of 5.11\% (ground truth) and 4.00\%
(OmniVoice) over all 102 languages. Omnilingual ASR is told the language of each
utterance. The protocol of that report sets it to romanised Urdu (\texttt{urd\_Latn})
for Urdu, whose FLEURS sentences are in Arabic script (the CER is then 80.27\% for the
ground truth and 28.73\% for OmniVoice), and to Cypriot Greek for Greek. For VoXtream3 we set it to Urdu in Arabic script
(\texttt{urd\_Arab}) and to Standard Modern Greek (\texttt{ell\_Grek}), the languages of
the test sentences. Without Urdu, the average CER
over the remaining 71 languages is 3.38\% for the ground truth, 2.85\% for OmniVoice and
3.16\% for VoXtream3.

\paragraph{Table~\ref{tab:longform}.} The baselines and the ground truth are those of
\citet{lim2026attentionbias}. Our evaluation of VoXtream3 differs from theirs in two
details: the words are placed in the segments by a CTC forced alignment of the Whisper
transcript, where they use Qwen3-ForcedAligner, and the speaker similarity is computed
with the ECAPA-TDNN of SpeechBrain \citep{ravanelli2021speechbrain} on 15\,s windows and
averaged over the windows of a segment. On the ground truth this reproduces their
similarity within 0.006 in every segment.

\section{Fine-tuning against training from scratch}
\label{app:scratch}

VoXtream3 is fine-tuned from an English model with its acoustic side frozen, so its
Depth Transformer and its MoG head have been trained on English speech only. To see
what this costs, we trained the same model from scratch: all 456M parameters start
from random values and are trained on the 80 languages for ten epochs, with a learning
rate of $2\times10^{-4}$ and no English stage. Table~\ref{tab:ablation_scratch} compares
the two models in English, in Chinese and in cross-lingual cloning.

\begin{table}[!htbp]
\caption{Fine-tuning from the English model with the acoustic side frozen (VoXtream3)
against training all parameters from scratch on the 80 languages: WER (English) and
CER (Chinese) in \%. Cross-lingual: CV3-Eval with an English prompt and Chinese text
(en$\to$zh), the mean of the other 11 directions, and the mean of all 12.
\textbf{Bold}: the lower error rate.}
\label{tab:ablation_scratch}
\centering
\small
\setlength{\tabcolsep}{4pt}
\resizebox{\textwidth}{!}{%
\begin{tabular}{lccccccccc}
\toprule
\multirow{2}{*}{Training} & \multicolumn{2}{c}{English} & \multicolumn{2}{c}{Chinese} & \multicolumn{2}{c}{CV3-Eval hard} & \multicolumn{3}{c}{CV3-Eval cross-lingual} \\
\cmidrule(lr){2-3}\cmidrule(lr){4-5}\cmidrule(lr){6-7}\cmidrule(lr){8-10}
 & \textit{test-en} & LS-PC & \textit{test-zh} & \textit{test-hard} & \textit{hard-en} & \textit{hard-zh} & en$\to$zh & other 11 & all 12 \\
\midrule
Fine-tuned (VoXtream3) & \textbf{1.52} & \textbf{1.61} & 1.52 & 6.88 & 5.84 & 8.81 & \textbf{7.23} & 5.26 & \textbf{5.42} \\
From scratch & 1.54 & 1.75 & \textbf{1.49} & \textbf{5.93} & \textbf{5.69} & \textbf{8.09} & 12.23 & \textbf{5.16} & 5.75 \\
\bottomrule
\end{tabular}}
\end{table}

The model trained from scratch is better on hard Chinese text. On \textit{test-hard} of
Seed-TTS-Eval its CER is 5.93\%, against 6.88\% for the fine-tuned model and 6.08\% for
the best baseline of Table~\ref{tab:chinese}, and on the \textit{hard-zh} subset of
CV3-Eval it is 8.09\% against 8.81\%. Tongue twisters and repeated words are where an
acoustic side that has been trained on Chinese helps; on the regular sentences of
\textit{test-zh} the two models are level.

It is less stable, however. When an English voice is cloned into Chinese, its CER rises
to 12.23\%, against 7.23\% for the fine-tuned model, and it stayed between 12\% and 14\%
with every decoding configuration we tried. In the other 11 cross-lingual directions
the two models are close (5.16\% and 5.26\%), and no direction of the fine-tuned model
is above 8\%. The fine-tuned model is also the better one in English, on both test sets.

Fine-tuning is thus not the best choice in every test, but it has no failure of this
kind, and it is cheaper: 286M of the parameters are trained, and the English model is
reused. For these reasons the fine-tuned model is the VoXtream3 of this report.

\begin{table}[p]
\caption{Per-language results on the MiniMax multilingual test set: WER in \% (CER for
Arabic, Cantonese, Chinese, Greek, Hindi, Japanese, Korean, Thai and Vietnamese) and
speaker similarity (SIM). Baseline results are taken from the reports listed in
Appendix~\ref{app:provenance}. For VoXtream3, the Latin letters that stand in for
look-alike Cyrillic ones in 11 of the 100 Russian sentences were corrected before
synthesis and scoring. \textbf{Bold}: best, \underline{underline}: second best.}
\label{tab:minimax_full}
\centering
\footnotesize
\setlength{\tabcolsep}{5pt}
\renewcommand{\arraystretch}{0.93}
\begin{tabular}{lcccccc}
\toprule
Language & VoxCPM2 & Audio8-TTS & Fish Audio S2 & FireRedTTS3 & OmniVoice & VoXtream3 \\
\midrule
\multicolumn{7}{c}{WER/CER (\%) $\downarrow$} \\
\midrule
Arabic & 13.05 & 2.40 & 3.50 & 1.75 & \underline{1.39} & \textbf{1.32} \\
Cantonese & 38.58 & 31.35 & 30.67 & 40.32 & \textbf{17.71} & \underline{24.58} \\
Chinese & 1.14 & 1.11 & \textbf{0.73} & \underline{0.91} & 1.01 & 1.26 \\
Czech & 24.13 & 8.63 & \textbf{2.84} & 3.17 & \underline{2.86} & 3.12 \\
Dutch & \textbf{0.91} & 1.72 & \underline{0.99} & 1.15 & 1.36 & 1.58 \\
English & 2.29 & 2.16 & \underline{1.62} & 2.12 & \textbf{1.56} & 2.57 \\
Finnish & \textbf{2.63} & 5.07 & 3.33 & \underline{3.10} & 3.75 & 3.49 \\
French & 4.53 & 3.20 & \underline{3.05} & 5.28 & 3.35 & \textbf{2.58} \\
German & 0.68 & 0.90 & \underline{0.55} & 0.69 & 0.96 & \textbf{0.39} \\
Greek & 2.84 & 4.18 & 5.74 & \underline{1.24} & \textbf{1.06} & 1.55 \\
Hindi & 19.70 & 9.21 & 14.64 & 7.02 & \textbf{4.33} & \underline{6.66} \\
Indonesian & \textbf{1.08} & 2.13 & 1.46 & 1.42 & 1.97 & \underline{1.35} \\
Italian & 1.56 & 1.96 & \underline{1.27} & 2.28 & 2.07 & \textbf{0.66} \\
Japanese & 4.63 & 5.14 & \textbf{2.76} & \underline{3.60} & 4.03 & 3.81 \\
Korean & \underline{1.96} & 3.73 & \textbf{1.18} & 2.42 & 2.65 & 2.32 \\
Polish & \underline{1.14} & 1.96 & 1.26 & 1.22 & \textbf{0.87} & 1.71 \\
Portuguese & 1.94 & 2.23 & \textbf{1.14} & 1.79 & 2.51 & \underline{1.37} \\
Romanian & 21.58 & 17.43 & 10.74 & \textbf{1.93} & 2.42 & \underline{2.27} \\
Russian & 3.63 & 3.07 & 2.40 & 3.28 & \underline{2.23} & \textbf{1.72} \\
Spanish & 1.44 & 1.35 & \textbf{0.91} & 1.21 & \underline{1.03} & 1.09 \\
Thai & \underline{2.96} & 6.67 & 4.23 & \textbf{1.87} & 3.98 & 3.06 \\
Turkish & \underline{0.82} & 1.56 & 0.87 & 0.92 & 2.17 & \textbf{0.69} \\
Ukrainian & 6.32 & 16.34 & 2.30 & \textbf{0.55} & 1.77 & \underline{1.18} \\
Vietnamese & 3.31 & 7.97 & 7.41 & \textbf{0.86} & 1.37 & \underline{0.93} \\
\midrule
Average & 6.79 & 5.89 & 4.40 & 3.75 & \textbf{2.85} & \underline{2.97} \\
w/o Cantonese & 5.40 & 4.79 & 3.26 & \underline{2.16} & 2.20 & \textbf{2.03} \\
\midrule
\multicolumn{7}{c}{SIM $\uparrow$} \\
\midrule
Arabic & \textbf{0.791} & 0.704 & 0.750 & \underline{0.789} & 0.776 & 0.749 \\
Cantonese & 0.835 & 0.771 & 0.805 & \textbf{0.839} & \underline{0.838} & 0.829 \\
Chinese & \underline{0.825} & 0.795 & 0.816 & \textbf{0.842} & 0.821 & 0.809 \\
Czech & 0.783 & 0.733 & 0.798 & \textbf{0.861} & \underline{0.837} & 0.825 \\
Dutch & 0.808 & 0.705 & 0.730 & \textbf{0.843} & \underline{0.813} & 0.773 \\
English & 0.854 & 0.774 & 0.797 & \underline{0.868} & \textbf{0.884} & 0.831 \\
Finnish & \underline{0.890} & 0.791 & 0.819 & \textbf{0.899} & 0.864 & 0.863 \\
French & 0.735 & 0.666 & 0.698 & \textbf{0.810} & \underline{0.801} & 0.767 \\
German & 0.803 & 0.751 & 0.767 & \textbf{0.833} & \underline{0.812} & 0.782 \\
Greek & 0.860 & 0.791 & 0.795 & \textbf{0.893} & \underline{0.867} & 0.847 \\
Hindi & 0.856 & 0.817 & 0.821 & \textbf{0.872} & \underline{0.863} & 0.841 \\
Indonesian & 0.800 & 0.727 & 0.763 & \textbf{0.833} & \underline{0.805} & 0.781 \\
Italian & 0.780 & 0.737 & 0.747 & \textbf{0.836} & 0.812 & \underline{0.826} \\
Japanese & \textbf{0.828} & 0.789 & 0.796 & \textbf{0.828} & \textbf{0.828} & \underline{0.810} \\
Korean & \underline{0.833} & 0.785 & 0.817 & \textbf{0.866} & 0.828 & 0.816 \\
Polish & \underline{0.884} & 0.789 & 0.819 & \textbf{0.898} & 0.877 & 0.833 \\
Portuguese & 0.837 & 0.786 & 0.781 & \textbf{0.863} & \underline{0.859} & 0.811 \\
Romanian & 0.797 & 0.733 & 0.733 & \textbf{0.862} & \underline{0.836} & 0.834 \\
Russian & \underline{0.811} & 0.749 & 0.790 & \textbf{0.847} & 0.783 & 0.794 \\
Spanish & \underline{0.831} & 0.745 & 0.776 & \textbf{0.863} & 0.804 & 0.791 \\
Thai & \underline{0.840} & 0.776 & 0.786 & 0.833 & \textbf{0.841} & 0.828 \\
Turkish & \textbf{0.871} & 0.765 & 0.835 & \underline{0.866} & 0.851 & 0.841 \\
Ukrainian & \underline{0.798} & 0.694 & 0.747 & \underline{0.798} & \textbf{0.810} & 0.765 \\
Vietnamese & \underline{0.806} & 0.712 & 0.740 & \textbf{0.813} & 0.804 & 0.797 \\
\midrule
Average & 0.823 & 0.754 & 0.780 & \textbf{0.848} & \underline{0.830} & 0.810 \\
\bottomrule
\end{tabular}
\end{table}

\begin{table}[p]
\caption{Per-language CER (\%) on FLEURS-Multilingual-102 for the 72 languages
supported by VoXtream3. Ground-truth and OmniVoice values are those of
\citet{zhu2026omnivoice}. The recognizer is told the language of each utterance: their
protocol sets it to romanised Urdu for Urdu and to Cypriot Greek for Greek, whereas for
VoXtream3 we set it to Urdu in Arabic script and to Standard Modern Greek.
\textbf{Bold}: the lower CER of OmniVoice and VoXtream3.}
\label{tab:fleurs_per_language}
\centering
\setlength{\tabcolsep}{4pt}
\resizebox{\textwidth}{!}{%
\begin{tabular}{lccclccc}
\toprule
Language & Ground truth & OmniVoice & VoXtream3 & Language & Ground truth & OmniVoice & VoXtream3 \\
\midrule
Afrikaans & 3.54 & 3.08 & \textbf{2.92} & Latvian & 1.87 & \textbf{1.55} & 1.60 \\
Amharic & 4.98 & \textbf{7.30} & 8.70 & Lithuanian & 2.98 & \textbf{2.05} & 3.00 \\
Armenian & 1.38 & \textbf{1.45} & 1.79 & Macedonian & 1.05 & \textbf{0.89} & 1.19 \\
Assamese & 5.29 & \textbf{3.92} & 4.51 & Malay & 1.59 & \textbf{1.19} & 1.70 \\
Azerbaijani & 2.60 & 3.20 & \textbf{2.25} & Malayalam & 2.99 & \textbf{3.40} & 3.91 \\
Belarusian & 1.80 & \textbf{1.00} & 1.71 & Maltese & 2.01 & \textbf{3.65} & 3.98 \\
Bengali & 4.10 & 3.08 & \textbf{3.07} & Maori & 4.90 & \textbf{1.98} & 2.72 \\
Bosnian & 1.61 & \textbf{0.66} & 2.34 & Marathi & 5.02 & \textbf{2.76} & 3.14 \\
Bulgarian & 1.66 & \textbf{0.87} & 1.26 & Mongolian & 4.78 & 4.26 & \textbf{3.86} \\
Cantonese & 11.01 & 21.92 & \textbf{13.59} & Nepali & 4.76 & \textbf{3.43} & 4.20 \\
Catalan & 1.17 & \textbf{0.86} & 1.14 & Norwegian Bokm{\aa}l & 1.50 & \textbf{1.14} & 1.92 \\
Chinese & 5.54 & \textbf{3.16} & 4.35 & Odia & 5.77 & \textbf{5.53} & 8.47 \\
Croatian & 4.64 & \textbf{0.93} & 2.65 & Oromo & 12.50 & 4.97 & \textbf{4.38} \\
Czech & 2.19 & \textbf{1.21} & 2.12 & Panjabi & 5.76 & \textbf{2.95} & 4.36 \\
Danish & 2.86 & \textbf{1.79} & 3.14 & Persian & 1.57 & \textbf{1.90} & 1.93 \\
Dutch & 2.01 & \textbf{1.87} & 2.50 & Polish & 1.14 & \textbf{0.61} & 2.37 \\
English & 2.63 & \textbf{1.67} & 2.97 & Portuguese & 1.45 & \textbf{1.22} & 2.45 \\
Estonian & 0.97 & \textbf{1.03} & 1.24 & Romanian & 2.15 & \textbf{0.94} & 1.49 \\
Finnish & 1.60 & 1.46 & \textbf{1.27} & Russian & 1.68 & \textbf{1.10} & 1.61 \\
French & 2.13 & 1.95 & \textbf{1.92} & Serbian & 1.36 & \textbf{0.82} & 2.65 \\
Georgian & 1.78 & 1.83 & \textbf{1.63} & Sindhi & 5.51 & \textbf{3.26} & 4.42 \\
German & 2.22 & \textbf{1.35} & 2.88 & Slovak & 2.76 & \textbf{0.85} & 1.12 \\
Greek & 2.31 & \textbf{1.57} & 2.37 & Slovenian & 2.40 & \textbf{1.20} & 1.60 \\
Gujarati & 3.06 & 2.74 & \textbf{2.54} & Spanish & 1.08 & \textbf{0.77} & 2.24 \\
Hebrew & 4.91 & 9.75 & \textbf{3.74} & Standard Arabic & 2.58 & \textbf{1.92} & 2.63 \\
Hindi & 2.54 & \textbf{2.64} & 3.45 & Swahili & 2.41 & 1.37 & \textbf{1.19} \\
Hungarian & 1.75 & \textbf{1.04} & 1.47 & Swedish & 2.14 & \textbf{1.43} & 1.77 \\
Icelandic & 2.82 & \textbf{3.77} & 4.82 & Tamil & 4.00 & 3.77 & \textbf{3.76} \\
Indonesian & 1.87 & 2.95 & \textbf{1.39} & Telugu & 4.51 & \textbf{3.77} & 4.02 \\
Irish & 17.56 & \textbf{8.52} & 8.59 & Thai & 6.98 & \textbf{7.71} & 8.91 \\
Italian & 1.27 & \textbf{1.56} & 2.83 & Turkish & 1.94 & 2.71 & \textbf{1.37} \\
Japanese & 7.70 & \textbf{5.96} & 7.15 & Ukrainian & 1.45 & 1.23 & \textbf{0.94} \\
Kannada & 2.84 & 2.70 & \textbf{1.82} & Urdu & 80.27 & 28.73 & \textbf{4.10} \\
Kazakh & 2.01 & 3.11 & \textbf{3.00} & Uzbek & 3.31 & \textbf{2.23} & 3.05 \\
Kirghiz & 2.33 & \textbf{1.80} & 2.80 & Vietnamese & 3.49 & \textbf{2.63} & 3.36 \\
Korean & 3.72 & \textbf{3.78} & 3.87 & Welsh & 3.91 & 3.37 & \textbf{3.15} \\
\bottomrule
\end{tabular}}
\end{table}

\end{document}